\pdfoutput=1
\documentclass[letterpaper]{article} 
\usepackage[preprint]{aaai2027}
\usepackage[hyphens]{url}  
\usepackage{graphicx} 
\usepackage{natbib}  
\usepackage{caption} 
\usepackage{algorithm}
\usepackage[noend]{algpseudocode}
\usepackage{tabularx,array,float}
\usepackage{multirow}
\usepackage{newfloat}
\usepackage{listings}
\DeclareCaptionStyle{ruled}{labelfont=normalfont,labelsep=colon,strut=off} 
\floatstyle{ruled}
\newfloat{listing}{tb}{lst}{}
\floatname{listing}{Listing}

\usepackage{booktabs}
\usepackage{xspace}

\newcommand{\sysname}{CKKStream\xspace}

\def\BibTeX{{\rm B\kern-.05em{\sc i\kern-.025em b}\kern-.08em
    T\kern-.1667em\lower.7ex\hbox{E}\kern-.125emX}}

\usepackage{tikz}
\usetikzlibrary{positioning,arrows.meta,calc}
\definecolor{boxbg}{gray}{0.94}
\definecolor{edge}{gray}{0.45}
\definecolor{accent}{RGB}{31,78,121}

\usepackage{amsmath,amssymb,amsfonts}

\title{\sysname: Memory-Efficient Fully Homomorphic LLM Inference via Quantized Plaintext Streaming}

\author {
    Yongwoo Oh\textsuperscript{\rm 1},
    Hyoungshick Kim\textsuperscript{\rm 2}\corresponding
}
\affiliations {
    \textsuperscript{\rm 1}DESILO Inc., Seoul, Republic of Korea\\
    \textsuperscript{\rm 2}Sungkyunkwan University, Suwon, Republic of Korea\\
    yongwoo.oh@desilo.ai, hyoung@skku.edu
}

\begin{document}

\maketitle

\begin{abstract}
Fully homomorphic encryption (FHE) can protect user inputs during large language model (LLM) inference, but existing systems do not scale to modern checkpoints. CKKS encoding expands public model weights to hundreds of gigabytes, and a single polynomial approximation per nonlinear operator must span the widest range the whole network produces, spending multiplicative depth and forcing the bootstrapping that dominates latency. We present \sysname, a checkpoint-compiled FHE inference system for the public-model setting, where model weights are public but user inputs and intermediate activations stay encrypted. Its quantized plaintext streaming stores CKKS weight plaintexts as narrow pre-RNS coefficients and materializes the level-specific residue-number-system representation only when each weight is used. Its softmax, SiLU, and RMSNorm operators take a separate compiled domain per layer and head, so each operator spans only its own range, cutting normalization depth to 14 and softmax normalization to two bootstraps. Against the closest baseline's reported 694-GB expanded-plaintext footprint, \sysname reduces encoded-weight storage to 12.1--85.9\,GB, an 8.1$\times$--57.5$\times$ reduction, and runs the complete 32-layer LLaMA-3.1-8B decoder stack on a 32-GB NVIDIA RTX 5090, where a one-layer online-decoding microbenchmark cuts cold host weight-I/O time by up to 4.9$\times$. Averaged over all 32 layers on an A100-80GB, per-layer decoder latency is 25\% above that of the fastest prior GPU system. Across four storage-precision tiers, \sysname reproduces every PyTorch decision on MRPC and selects the plaintext next token on 98--99\% of WikiText-2 windows, at a word-level perplexity cost of 1.5--2.5 points.
\end{abstract}

\section{Introduction}
\label{sec:introduction}

Running large language model (LLM) inference on a remote server exposes every user input, including private documents, proprietary source code, and confidential context, to the service provider \cite{liang2024merge,ye2026reconstruction}. Fully homomorphic encryption (FHE) removes this exposure: under the CKKS scheme, a server evaluates the model directly on encrypted inputs and never sees the plaintext \cite{ckks17}. Recent systems have shown that encrypted Transformer inference is feasible \cite{thor,moai,cachemir}, but none fits an 8B-parameter LLM within a consumer memory budget, for two reasons.

The first is a representation blow-up. In CKKS inference, each public weight block is encoded as a plaintext polynomial and expanded over the residue-number-system (RNS) moduli that ciphertext--plaintext multiplication requires, turning one logical weight into many arrays of ring coefficients and RNS limbs. The FHE-ready weights can exceed accelerator memory even when the original BF16 checkpoint fits comfortably on one GPU; the closest baseline reports 694\,GB of expanded plaintexts for an 8B model. Conventional low-bit quantization does not help, because it compresses the source tensor while the dominant footprint appears only after CKKS encoding and RNS expansion.

The second is the cost of covering the nonlinear domains. CKKS offers only additions and multiplications, so softmax, SiLU, and RMSNorm become polynomial approximations valid only on bounded intervals. Prior designs fit one approximation per operator for the whole network, so every layer pays for the widest range any layer produces. The cost compounds: wider domains demand higher-degree polynomials, higher degree consumes multiplicative levels, and an exhausted level budget forces bootstrapping, which dominates latency. In an 8B decoder the ranges differ sharply across layers and heads, so a single domain spends most of that depth on values that never arrive.

Our key observation is that both bottlenecks disappear when public-model FHE inference is formulated as \emph{checkpoint compilation}: everything derivable from the public checkpoint and a fixed public probe set is resolved once before deployment, so encrypted execution requires neither expanded weight replicas nor calibration after compilation.

\sysname realizes this principle through two components. \emph{Quantized plaintext streaming} encodes each weight plaintext at a reduced scale, stores its pre-RNS coefficients in a signed 16-bit container, and reconstructs on demand only the RNS--NTT limbs required at the current level; the homomorphic linear operation still receives a standard full-scale plaintext and remains unchanged. \emph{Checkpoint-compiled nonlinear operators} for softmax, SiLU, and RMSNorm derive their centering parameters, approximation domains, and normalization constants once from public plaintext traces of the checkpoint, then fix them for all encrypted inputs, eliminating runtime range estimation and encrypted maxima.

We implement \sysname and run the full 32-layer LLaMA-3.1-8B decoder stack end to end against the same model in PyTorch, with the streaming runtime measured on a single NVIDIA RTX~5090 with 32\,GB of memory. \sysname reduces encoded public-weight storage from the closest baseline's reported 694\,GB to 12.1--85.9\,GB, an $8.1\times$--$57.5\times$ reduction.
A one-layer online-decoding microbenchmark shows a $4.9\times$ reduction in cold host weight I/O, and a 32-layer full-forward benchmark a $25.6\times$ reduction in cumulative weight I/O and a 64.2\% reduction in wall time.

Our contributions are as follows:
\begin{itemize}
    \item We present \sysname, to our knowledge the first system to evaluate a complete 8B-parameter LLM decoder stack end to end under FHE on a single consumer GPU, where the closest baseline reports a 694\,GB expanded-plaintext footprint that requires multiple accelerators.

    \item We formulate FHE-native plaintext quantization at the CKKS coefficient level, combining analytical no-clipping scale selection with narrow, level-agnostic coefficient storage and fused on-demand RNS expansion, thereby reducing model residency and transfer costs without touching the homomorphic linear-algebra circuit.

    \item We compile a separate approximation domain per layer and head rather than one domain for the whole network, so each operator spans only its own range. This lowers normalization to depth $14$ against $16$ and $20$, and softmax normalization to two bootstraps against four, at the lowest reported SiLU depth while preserving task decisions and next-token predictions.
\end{itemize}

\section{Background and Related Work}
\label{sec:background}

\subsection{Homomorphic Encryption}
\label{sec:background-he}
Homomorphic encryption (HE) evaluates a function directly on ciphertexts without decryption. Gentry's bootstrapping~\cite{gentry2009} enabled unbounded depth by refreshing accumulated noise, and second-generation schemes~\cite{bgv12,fv12} made packed integer arithmetic practical. CKKS~\cite{ckks17} extends this to machine learning by encoding a vector $m\in\mathbb{C}^{N/2}$ at scale $\Delta$ into a degree-$N$ plaintext with $N/2$ SIMD slots. Additions and Galois-key rotations are cheap; each multiplication doubles the scale and is followed by a \emph{rescale} that drops one RNS prime and consumes a \emph{level}, fixing a ciphertext's multiplicative depth. Bootstrapping~\cite{ckksboot18} restores depleted levels homomorphically, but it is the costliest primitive: it consumes levels itself, adds approximation noise, and its keys dominate memory.

\begin{figure*}[t]
  \centering
  \hyphenpenalty=10000 \exhyphenpenalty=50
  \begin{tikzpicture}[
    every node/.style={font=\normalsize},
    bx/.style={draw=edge, fill=boxbg, rounded corners=1.5pt, align=center,
               inner sep=3pt, minimum height=8mm, font=\scriptsize},
    c1/.style={bx, text width=21mm}, c2/.style={bx, text width=24mm},
    c3/.style={bx, text width=25mm}, c4/.style={bx, text width=25mm},
    c5/.style={bx, text width=24mm}, wide/.style={bx, text width=53mm},
    ar/.style={-{Latex[length=1.8mm,width=1.4mm]}, draw=edge, semithick},
    arA/.style={-{Latex[length=2.2mm,width=1.7mm]}, draw=accent, thick},
    hdr/.style={font=\small\bfseries},
  ]
  \node[c1] (ckpt) {Public checkpoint};
  \node[c2, right=5mm of ckpt] (enc) {Encode at scale $2^{\ell}$};
  \node[c3, right=5mm of enc] (store) {Pre-RNS coefficient store};
  \node[c4, right=19mm of store] (expand) {Expand current level only};
  \node[c5, right=5mm of expand] (mult) {Ciphertext--plaintext multiply};
  \draw[ar] (ckpt) -- (enc); \draw[ar] (enc) -- (store); \draw[ar] (expand) -- (mult);
  \node[c1, below=5.5mm of ckpt] (fwd) {Plaintext forward on probe set};
  \node[c2, below=5.5mm of enc] (trace) {Public plaintext traces};
  \node[c3, below=5.5mm of store] (params) {Frozen operator parameters};
  \coordinate (onmid) at ($(expand.center)!0.5!(mult.center)$);
  \node[wide] (circuit) at (onmid |- params) {Data-independent encrypted circuit};
  \draw[ar] (ckpt) -- (fwd);
  \draw[ar] (fwd) -- (trace); \draw[ar] (trace) -- (params);
  \draw[arA] (store.east) -- node[fill=white, inner sep=1.5pt, font=\small\bfseries,
    text=accent] {Stream} (expand.west);
  \draw[arA] (params.east) -- node[fill=white, inner sep=1.5pt, font=\small\bfseries,
    text=accent] {Load} (circuit.west);
  \coordinate (mid) at ($(store.east)!0.5!(expand.west)$);
  \coordinate (topy) at ($(ckpt.north)+(0,3.5mm)$);
  \coordinate (hy) at ($(ckpt.north)+(0,1.0mm)$);
  \coordinate (boty) at ($(circuit.south)+(0,-2mm)$);
  \draw[dashed, edge] (mid |- topy) -- (mid |- boty);
  \coordinate (offc) at ($(ckpt.center)!0.5!(store.center)$);
  \node[hdr, anchor=south] at (offc |- hy)
    {Offline compilation \textnormal{\scriptsize(once per checkpoint)}};
  \node[hdr, anchor=south] at (onmid |- hy)
    {Online encrypted inference \textnormal{\scriptsize(every query)}};
  \node[font=\small\bfseries, left=3mm of ckpt] {(a)};
  \node[font=\small\bfseries, left=3mm of fwd] {(b)};
  \end{tikzpicture}
  \caption{\sysname compiles a public checkpoint once before deployment into (a)~a reduced-scale pre-RNS weight store expanded per level on demand and (b)~frozen per-layer/head softmax, SiLU, and RMSNorm parameters derived from public probe traces. Online, every query executes the same data-independent 32-layer encrypted circuit.}
  \label{fig:pipeline}
\end{figure*}
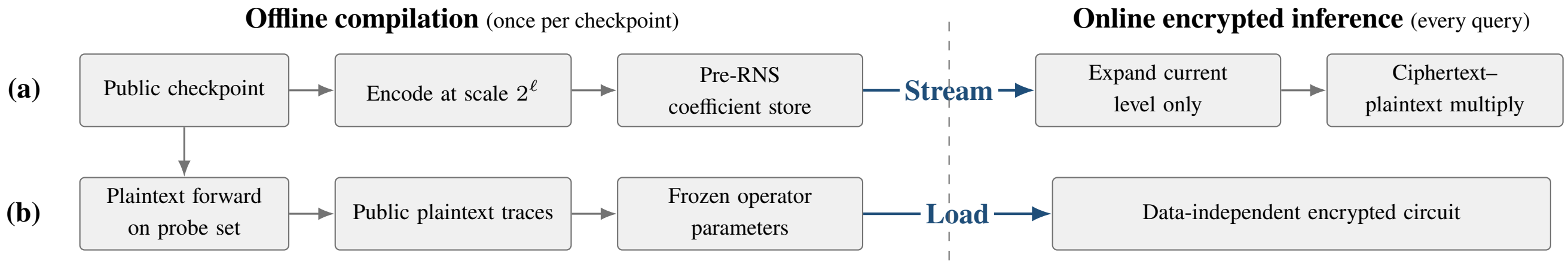

\subsection{Why LLM Inference under HE Is Hard}
\label{sec:background-hard}
A Transformer stresses CKKS in three ways: (i)~softmax lacks a practical encrypted maximum, so long-tailed LLM activations make network-wide polynomial bounds expensive; (ii)~bootstrapping is structural---one layer spends tens of levels (polynomial softmax alone takes $16$ against a budget of ${\approx}15$) and dominates latency; and (iii)~$15$--$20$-bit per-operation accuracy must survive hundreds of compositions across $32$ layers, requiring per-checkpoint magnitude control.

\subsection{Encrypted Transformer and LLM Inference}
\label{sec:related-encrypted}
Interactive designs, including private text generation~\cite{liang2024merge} and reconstruction-resistant serving~\cite{ye2026reconstruction}, reach low latency but require per-layer client communication. We instead target non-interactive evaluation, which runs the whole network homomorphically and returns a single encrypted result. \citet{zimerman2024polynomial} evaluated polynomialized transformers under HE, and NEXUS~\cite{zhang2025nexus} introduced a shallow softmax approximation whose accuracy degrades on wider LLM score ranges. THOR~\cite{thor} fits a deeper approximation over a wider domain at higher multiplicative depth and more bootstrapping. MOAI~\cite{moai} optimizes the encrypted module structure, and Cachemir~\cite{cachemir} extends non-interactive evaluation to generative LLMs with a KV cache and interleaved replicated packing.

All of these systems keep public weights as fully expanded RNS plaintexts ($694$\,GB in Cachemir) and use a single network-wide approximation domain per nonlinear operator. \sysname departs from both by streaming narrow pre-RNS coefficients on demand and compiling a separate domain per layer and head.

\subsection{Low-Precision Model Representations}
\label{sec:background-quantization}

Neural-network quantization reduces source-tensor storage, memory
traffic, and arithmetic cost through binary and integer weights,
post-training rounding, outlier-aware scaling and rotation, and
practical blockwise formats~\cite{courbariaux2015binaryconnect,xnornet,jacob2018,adaround,
llmint8,smoothquant,awq,quarot,gptq,llamacpp}.
These methods replace the original weights with low-bit
approximations and execute with low-precision or dequantized
arithmetic. Our target is different: CKKS creates the dominant
footprint after encoding and RNS expansion. We reconstruct a
conventional full-scale CKKS plaintext from narrow pre-RNS
coefficients, using blockwise scaling in the 8-bit tier so local
coefficients are not governed by a global maximum.

\section{Overview of \sysname}
\label{sec:overview}
\sysname resolves every checkpoint-derivable decision before deployment, so
that encrypted execution runs a circuit that is fixed and identical for every
query.

\paragraph{System and threat model.}
A server hosts a public model checkpoint (parameters, architecture, and
tokenizer) and serves inference over private client inputs. The client
encrypts its input activations under CKKS; the server evaluates the full
decoder stack homomorphically and returns encrypted outputs that only the
client can decrypt, keeping all intermediate activations encrypted throughout.
Under a semi-honest server, confidentiality follows from the semantic security
of CKKS under the RLWE assumption; input length and timing side channels are
out of scope.

\paragraph{Compilation pipeline.}
Offline compilation runs once per checkpoint in two independent passes whose outputs are frozen thereafter (Figure~\ref{fig:pipeline}). The \emph{weight pass} (Figure~\ref{fig:pipeline}a) encodes each packed weight block at a reduced scale into pre-RNS integer coefficients without executing the model. The \emph{operator pass} (Figure~\ref{fig:pipeline}b) forwards a fixed public probe set---100 independent samples per operator family from WikiText for the base checkpoint and MRPC training text for the task-adapted one---through the plaintext checkpoint to record each head's attention scores, each MLP layer's gate activations, and each normalization site's mean-square statistic. From these traces, the compiler synthesizes one parameter set per operator instance: the softmax shift and contraction schedule per layer and head, the SiLU input bound and polynomial per layer, and the RMSNorm bound and initial affine map per layer and site.

\paragraph{Encrypted execution.}
At inference, the runtime streams the stored coefficients into the homomorphic
kernels, expanding them only to the RNS moduli active at the current level,
and evaluates the nonlinear operators with the frozen parameters. No client
input, dataset identifier, per-input range estimate, or encrypted maximum
enters the selection of any circuit parameter, so every query against a given
checkpoint executes the same instruction sequence. We use
\emph{calibration-free} in this restricted sense: the probe traces are
consumed once during compilation and no data conditions the circuit at
deployment. The compiled domains are correspondingly fixed, and we make no
claim that they remain valid under arbitrary input distributions. On 18
held-out 512-token windows, 2 of the 1,024 softmax sites and none of the 32
SiLU or 64 RMSNorm sites leave their compiled intervals.
With the compiled SiLU (Eq.~\eqref{eq:silu-approx}) and RMSNorm policies held fixed alongside a frozen degree-7 softmax reciprocal initializer, 249 of 256 inputs from PG-19~\cite{rae2020compressive}, arXiv and PubMed~\cite{cohan2018discourse}, and APPS~\cite{hendrycks2021apps} pass our joint criterion (top-1 agreement and $\le 0.01$ in centered-logit relative $L_2$, probability total variation, and complex-hidden relative $L_2$).

\section{Quantized Plaintext Streaming}
\label{sec:quantization}

\subsection{Storage Representation}
\label{sec:qps-representation}
Let $m\in\mathbb{C}^{N/2}$ be a packed weight vector from the public BF16
checkpoint and let the target CKKS scale be $\Delta=2^L$, with $L=40$ in our
implementation. Direct encoding constructs $p_L(m)$, which in RNS--NTT form
is the dominant memory term, so we never store it. For a storage exponent
$\ell<L$ we instead encode $q_\ell(m)$, keep it in a signed 16-bit container,
and reconstruct $\widetilde p_\ell(m)$ at execution time:
\begin{subequations}
\begin{align}
    p_L(m)&=\left\lfloor2^L\sigma^{-1}(m)\right\rceil,
    \label{eq:direct-encoding}\\
    q_\ell(m)&=\left\lfloor2^\ell\sigma^{-1}(m)\right\rceil,
    \qquad
    \widetilde p_\ell(m)=2^{L-\ell}q_\ell(m).
    \label{eq:preencode}
\end{align}
\end{subequations}
Both plaintexts are read at the same logical scale $2^L$, so the homomorphic
linear operation is unchanged; the only question is how far
$\widetilde p_\ell(m)$ can drift from $p_L(m)$, which the scale $\ell$
controls.

\subsection{Selecting the Storage Scale}
\label{sec:int16-scale}
Let $\mathcal{B}_{M,G}$ be the plaintext blocks of projection group $G$ in
checkpoint $M$. For $b\in\mathcal{B}_{M,G}$, let $m_b$ be the packed slot
vector and $a_b=\sigma^{-1}(m_b)$ its coefficients. With
$\rho_b=(\tfrac{2}{N}\sum_i|m_{b,i}|^2)^{1/2}$, the uniform-rounding model
predicts a relative decoded RMS error
\begin{equation}
    \widehat\varepsilon_b(\ell)=\frac{\sqrt{N/12}}{2^\ell\rho_b}.
    \label{eq:parseval-scale-error}
\end{equation}
Under our encoder normalization, Parseval's identity equates the
coefficient-domain $\ell_2$ error with this slot-domain RMS error; on random
vectors and packed weight plaintexts, the two agreed to a relative
$3.3\times10^{-15}$, so the transform adds no rounding energy.

Because Eq.~\eqref{eq:parseval-scale-error} grows as $\rho_b$ shrinks, the
group worst case is set by
$\rho_{\min}^{M,G}=\min_{b\in\mathcal{B}_{M,G},\,\rho_b>0}\rho_b$. Requiring
the storage error to stay below the BF16 resolution
$\tau_{\mathrm{BF16}}=2^{-8}/\sqrt3$ gives, for $N=2^{16}$, the lower bound
$\ell\ge\ell_{\mathrm{acc}}^{M,G}=\lceil15-\log_2\rho_{\min}^{M,G}\rceil$,
while the int16 container gives the opposing upper bound
$\ell\le\ell_{\mathrm{range}}^{M,G}
=\max\{\ell:\max_{b}\|q_{b,\ell}\|_\infty\le32767\}$.
An int16 representation is feasible exactly when
$\ell_{\mathrm{acc}}^{M,G}\le\ell\le\ell_{\mathrm{range}}^{M,G}$.
Since the rounding error decreases monotonically in $\ell$, we deploy the
largest feasible exponent, $\ell^\star=\ell_{\mathrm{range}}^{M,G}$, and
confirm it with the exact direct-versus-split discrepancy
(Table~\ref{tab:coeff-audit}).

\begin{table}[t]
\centering
\small
\setlength{\tabcolsep}{5pt}
\begin{tabular}{@{}lcccc@{}}
\toprule
\textbf{Checkpoint} & $\rho_{\min}$ & $\ell_{\mathrm{acc}}$
& $\ell_{\mathrm{range}}$ & $\ell^\star$ \\
\midrule
LLaMA-3.1-8B & 0.0071288 & 23 & 25 & 25 \\
TinyLLaMA    & 0.0079740 & 22 & 23 & 23 \\
\bottomrule
\end{tabular}
\caption{Per-checkpoint coefficient audit over the
$q/k/v/o/\text{gate}/\text{up}/\text{down}$ scope.
$\ell_{\mathrm{acc}}$ is the accuracy lower bound and
$\ell_{\mathrm{range}}$ the int16 no-clipping upper bound; the deployed
exponent $\ell^\star$ is the largest feasible value.}
\label{tab:coeff-audit}
\end{table}

\subsection{Precision Tiers}
\label{sec:tiers}

The audit above fixes the 16-bit tier at $\ell^\star$ (25 for LLaMA-3.1-8B,
23 for TinyLLaMA), with the expansion kernel restoring the factor
$2^{L-\ell^\star}$. The other tiers reuse the same split-scale recipe. The
64-bit tier stores
the full-scale coefficients of Eq.~\eqref{eq:direct-encoding} and adds no
rounding beyond CKKS encoding; the 32-bit tier stores $q_{32}(m)$ in a
range-checked int32 container and restores $2^{8}$ on expansion. Eight-bit
storage cannot share one global scale, since a scale that fits the largest
coefficient into $[-127,127]$ leaves typical coefficients only a few
effective bits. We therefore use blockwise $\mathrm{Q8\_0}$
storage~\cite{llamacpp,gptq,awq}: coefficients are grouped into blocks of $32$, each
block keeps one fp32 scale $s_b=\mathrm{absmax}(\mathrm{block})/127$ and an
int8 mantissa per coefficient, and the kernel dequantizes
$\tilde c=\lfloor q\cdot s_b\rceil$ before applying the residual scale.
Storage is $1.125$ bytes per coefficient, versus $2$, $4$, and $8$
for the 16-, 32-, and 64-bit tiers.

\section{Encrypted Execution}
\label{sec:design}

\subsection{Streaming Linear Layers}
\label{sec:design-linear}
All Transformer affine maps are ciphertext--plaintext operations
$\mathbf{y}=W\mathbf{x}+\mathbf{b}$, where the activation $\mathbf{x}$ is
encrypted and the weights and optional bias $\mathbf{b}$ are public, covering
the $Q/K/V$, attention-output, and MLP projections of LLaMA-style models.

\paragraph{IRP--BSGS matrix multiplication.}
We adopt the interleaved replicated packing (IRP) of
Cachemir~\cite{cachemir}. Let $N_s$ be the number of CKKS slots and let
$\bar d_{\mathrm{in}},\bar d_{\mathrm{out}}$ be packing-compatible padded
dimensions. A power-of-two replication factor $t=N_s/\bar d_{\mathrm{in}}$
allows one IRP plaintext to hold $t$ matrix diagonals, so
$W\in\mathbb{R}^{\bar d_{\mathrm{out}}\times\bar d_{\mathrm{in}}}$ needs
$K=\lceil\bar d_{\mathrm{in}}\bar d_{\mathrm{out}}/N_s\rceil
=\lceil\bar d_{\mathrm{out}}/t\rceil$ plaintexts. We evaluate these $K$
diagonals with baby-step giant-step (BSGS), choosing $M,G$ with $MG\ge K$, at
\begin{equation}
    C_{\mathrm{pmult}}=K,\qquad
    C_{\mathrm{rot}}=M+G-2+2\log_2 t,
    \label{eq:irp-cost}
\end{equation}
where the last term covers input replication and output reduction. The final
unused-slot mask is absorbed into the next public multiplication.

\paragraph{Level-agnostic weight residency.}
We retain each IRP diagonal as the pre-encoded coefficients of
Eq.~\eqref{eq:preencode} at the storage scale of
\S\ref{sec:int16-scale}, rather than in expanded RNS form. At
execution time the coefficients are expanded only to the RNS moduli active
at the projection's current level and streamed into the multiply--accumulate
kernel, so the same stored weight is valid at every level. If an expanded
plaintext uses $L$ RNS limbs of $w$ bits while the stored coefficient uses
$b$ bits, the resident-memory reduction is about $Lw/b$.

\paragraph{Complex-slot reuse, fusion, and scheduling.}
For real activations,
$(W_1+iW_2)x=W_1x+iW_2x$ evaluates paired gated-MLP
projections in one complex-folded IRP call; fused QKV is one
rectangular projection, and two ciphertexts at the same level can
share one complex bootstrap. Public maps compose into the weight,
for example $R_pW_q$ for RoPE. We schedule each projection at its
deepest admissible level and retain rotation keys only for invoked
amounts and levels. For LLaMA-3.1-8B,
$N_s=32{,}768$, $\bar d_{\rm in}=\bar d_{\rm out}=4{,}096$,
$t=8$, and $K=512$; $M=16,G=32$ gives 512 plaintext
multiplications and 52 rotations.

\subsection{Checkpoint-Compiled Softmax}
\label{sec:softmax}

Because homomorphic exponential and reciprocal approximations require bounded intervals, fixed network-wide domains either lose accuracy on wide LLM score ranges (NEXUS~\cite{zhang2025nexus}) or incur heavy depth (THOR/Cachemir~\cite{thor,cachemir}). We instead derive a fixed public center $c_{\ell,h}$, contraction depth $k$, and squaring factors $\{\delta_r\}$ per checkpoint, layer, and head from the public traces of \S\ref{sec:overview}, with no per-query statistic or encrypted maximum.

For head $(\ell,h)$ with compiled center $c_{\ell,h}$ and
$\widetilde{x}_i=x_i-c_{\ell,h}$, we evaluate the exponential on a contracted
interval and recover by squaring,
\begin{equation}
    z_i^{(0)}=P_{\exp}\!\left(\frac{\widetilde{x}_i}{2^k}\right),
    \qquad
    z_i^{(r+1)}=\delta_r\!\left(z_i^{(r)}\right)^2 ,
    \label{eq:softmax-exp}
\end{equation}
where $P_{\exp}$ is a low-depth polynomial and each public $\delta_r$ is
common to the head, so the accumulated factor cancels in normalization and no
encrypted division is needed during the $k$ squarings. We fuse normalization
with the score--value product: for value block $b$,
\begin{equation}
    D=\sum_i z_i^{(k)},\quad
    N_b=\sum_i z_i^{(k)}V_{i,b},\quad
    O_b=\frac{N_b}{D}.
    \label{eq:fused-softmax}
\end{equation}

The reciprocal uses a wide-domain coupled-factor Goldschmidt iteration with 13 corrections partitioned as $5+5+3$. At each non-final boundary, only the shared correction factor is bootstrapped and applied identically to the denominator and every numerator block, so normalization needs two bootstraps regardless of the block count. Algorithm~\ref{alg:supp-softmax} in Appendix~\ref{sec:supp-softmax} gives the complete procedure.

Table~\ref{tab:softmax-comparison} reports the circuit cost and precision.
Prior work reports one total depth, whereas our reciprocal is segmented by
two bootstrap boundaries, so we give the implemented depth schedule;
precision is $-\log_2(\mathrm{RMS})$. The measured exponential recovery
reaches $23.77$ bits and the wide-domain reciprocal $15.43$ bits at the lower endpoint $a_0=0.00125$, so we report $15.43$ bits as the conservative kernel precision and defer end-to-end errors to the evaluation.

\begin{table}[t]
\centering
\small
\setlength{\tabcolsep}{3pt}
\renewcommand{\arraystretch}{1.1}
\begin{tabular}{@{}lcccc@{}}
\toprule
& \multicolumn{2}{c}{\textbf{Depth}} & & \\
\cmidrule(lr){2-3}
\textbf{Method} & \textbf{Exp.} & \textbf{Recip.}
& \textbf{Bootstraps} & \textbf{Precision}\\
\midrule
NEXUS         & \multicolumn{2}{c}{16 total} & --    & 5.73 \\
THOR/Cachemir & \multicolumn{2}{c}{43 total} & 4     & 14.99 \\
Ours          & $4+5$ & $5+5+3$              & 2     & 15.43 \\
\bottomrule
\end{tabular}
\caption{Homomorphic softmax methods. Depth is multiplicative, split by
bootstrap boundary for our stages; the reciprocal runs $13$ Goldschmidt
corrections as $5+5+3$. Precision is $-\log_2(\mathrm{RMS})$ in bits against
plaintext.}
\label{tab:softmax-comparison}
\end{table}

\subsection{Activation and Normalization}
\label{sec:activation-normalization}

The MLP applies $\operatorname{SiLU}(x)=x/(1+e^{-x})$ and each block uses
RMSNorm; both are nonlinear and need bounded approximations.
Table~\ref{tab:nonlinear} summarizes their multiplicative depth and measured
precision against prior work.

\paragraph{Layer-aware SiLU.}
THOR fits GELU and Tanh with composite least-squares polynomials and Cachemir
adapts this to SiLU, reporting $27.54$ bits of modulewise RMSE at depth
$10$~\cite{thor,cachemir}. A single fixed polynomial is inefficient for
LLaMA because the SiLU input range varies across layers, so we compile a
per-layer policy. Let $\{\mathbf g_\ell^{(t)}\}_t$ be the gate traces at layer
$\ell$, obtained by forwarding the fixed public probe set of
\S\ref{sec:overview} through the plaintext checkpoint and indexed by
probe $t$. We then set
\begin{equation}
    \begin{gathered}
      D_\ell = 1.2\max_t\|\mathbf g_\ell^{(t)}\|_\infty, \;
      \widetilde W_\ell^{\mathrm{gate}} = D_\ell^{-1}W_\ell^{\mathrm{gate}},\\
      \widehat{\operatorname{SiLU}}_\ell(\mathbf g_\ell)
        = P_\ell\!\left(\mathbf g_\ell/D_\ell\right),
    \end{gathered}
    \label{eq:silu-approx}
\end{equation}
so normalization folds into the public gate projection and adds no
homomorphic level. We fit $P_\ell(z)\approx\operatorname{SiLU}(D_\ell z)$ on
$z\in[-1,1]$ and pick between monomial Paterson--Stockmeyer and Chebyshev
BSGS candidates under the gated-MLP criterion
\begin{equation}
    \max\{\epsilon_{\mathrm{SiLU}},\epsilon_{\mathrm{SwiGLU}},
    \epsilon_{\mathrm{down}}\}\le 2^{-14},
    \label{eq:silu-admission}
\end{equation}
where each $\epsilon$ is the relative RMS error $\|y_{\mathrm{approx}}-y_{\mathrm{ref}}\|_2/\|y_{\mathrm{ref}}\|_2$ against a float64 reference on the probe gate traces, measured after the SiLU polynomial, after the product with the up branch, and after $W_{\mathrm{down}}$, so that error amplification along the gated path is checked. The $2^{-14}$ threshold is an empirical compile budget five bits below the BF16 weight resolution. The construction
supports degrees up to $112$ within depth $7$ and needs no bootstrap. On the
SiLU stage alone it reaches $16.73$ bits (Table~\ref{tab:nonlinear}), and
across TinyLLaMA and LLaMA-3.1-8B the worst discrepancy over all three
boundaries of Eq.~\eqref{eq:silu-admission} is $5.92\times10^{-5}$, or
$14.0$ bits, which clears the criterion. Prior designs report higher
component precision, $27.54$ bits for THOR and Cachemir and $26.78$ for
MOAI, but precision beyond the admission threshold does not change the
encrypted output, whereas depth does: at depth $7$ we spend three fewer
levels than THOR and Cachemir.

\paragraph{Wide-domain RMSNorm.}
For hidden dimension $d$,
$v=\epsilon+\tfrac1d\sum_{j=1}^{d}x_j^2$ and
$y_i=\gamma_i x_i v^{-1/2}$. A single narrow interval is insufficient because
$v$ varies across checkpoints, layers, and sites, so we compile a public
upper bound $U_{\ell,s}$ from the same public plaintext traces and normalize
$u=v/U_{\ell,s}\in[\underline u_{\ell,s},1]$. We initialize the inverse
square root with a public affine map $z_0=a_{\ell,s}+b_{\ell,s}u$ and refine
with Newton--Schulz iterations
$g_t=\tfrac12(3-u z_t^2)$ and $z_{t+1}=z_t g_t$, giving
$\widehat y_i=\gamma_i x_i\,z_T/\sqrt{U_{\ell,s}}$. For sparse packed layouts
the correction uses an identity background
$\widetilde g_t=1+\mathbf{m}\odot(g_t-1)$ with public live-slot mask
$\mathbf{m}$, so live slots take the Newton correction and inactive slots
keep the identity. It reaches $15.65$ bits at depth $14$
(Table~\ref{tab:nonlinear}), improving on both prior constructions in depth
and precision at once: THOR and Cachemir spend depth $16$ for $10.81$ bits,
and MOAI depth $20$ for $9.69$ bits.

\begin{table}[t]
\centering
\small
\setlength{\tabcolsep}{6pt}
\renewcommand{\arraystretch}{1.1}
\begin{tabular}{@{}lrrrr@{}}
\toprule
& \multicolumn{2}{c}{\textbf{SiLU}} & \multicolumn{2}{c}{\textbf{Norm}} \\
\cmidrule(lr){2-3}\cmidrule(lr){4-5}
\textbf{Method} & \textbf{D} & \textbf{bits} & \textbf{D} & \textbf{bits} \\
\midrule
NEXUS         & 14 & 2.40  & 16 & $-31.85$ \\
THOR/Cachemir & 10 & 27.54 & 16 & 10.81 \\
MOAI          & 7  & 26.78 & 20 & 9.69 \\
Ours          & 7  & 16.73 & 14 & 15.65 \\
\bottomrule
\end{tabular}
\caption{Multiplicative depth $D$ and precision of the nonlinear
approximations, measured per stage in isolation as $-\log_2$ RMSE against
plaintext. Prior-work values are as reported by Cachemir~\cite{cachemir}.
For \sysname, the gated-MLP criterion is stricter than the SiLU entry alone.}
\label{tab:nonlinear}
\end{table}

\subsection{Evaluation-Key Management}
\label{sec:key-management}

Both bootstrapping (for its approximate DFT and inverse DFT stages) and the
linear layers (for BSGS rotations) require Galois rotation keys, which make up
the largest share of key material. Rather than storing separate copies, we
enumerate the required rotation amounts, keep one key per amount at its
highest invoked level, and share it between linear layers and bootstrapping.

\begin{table*}[t]
  \centering
  \footnotesize
  \setlength{\tabcolsep}{4pt}
  \begin{tabular}{l rr rr rrr rr}
  \hline
   & \multicolumn{2}{c}{MOAI} & \multicolumn{2}{c}{THOR}
   & \multicolumn{3}{c}{Cachemir}
   & \multicolumn{2}{c}{Ours (512 tokens)} \\
  \cline{2-3}\cline{4-5}\cline{6-8}\cline{9-10}
  Operation
   & Level & Time
   & Level & Time
   & Level & Time(CPU) & Time(GPU)
   & Level & Time(GPU) \\
  \hline
  $Q,K,V$
   & 10$\to$13 & 1968.44
   & 8$\to$13 & 2010.65
   & 4 & 3.98 & 0.15 & 5 & 0.03 \\
  RoPE \& Cache
   & 12 & 2.61
   & 11 & 2.68
   & 3 & 2.71 & 0.01 & 4 & 0.05 \\
  $Q\cdot K^{\top}$
   & 11 & 693.27
   & 10 & 329.85
   & 2 & 0.79 & 0.09 & 2 & 0.15 \\
  Softmax
   & 10 & 158.32
   & 8$\to$13 & 160.88
   & 0$\to$9 & 19.78 & 0.02 & 0$\to$12 & 0.28 \\
  Score$\cdot V$
   & 2 & 163.91
   & 2 & 65.60
   & 2 & 1.72 & 0.04 & 2 & 0.28 \\
  Output projection
   & 1 & 54.53
   & 0$\to$13 & 670.22
   & 0$\to$7 & 2.20 & 0.06 & 0$\to$12 & 0.05 \\
  Add \& Norm
   & 0$\to$13 & 551.04
   & 11 & 640.64
   & 6 & 7.65 & 0.01 & 3 & 0.19 \\
  Up \& Gate projection
   & 6 & 2854.22
   & 8 & 2777.67
   & 3 & 2.96 & 0.34
   & 1$\to$12 & 0.05 \\
  SiLU
   & 5$\to$13 & 881.92
   & 6$\to$13 & 3673.60
   & 0$\to$13 & 14.35 & 0.01
   & 4 & 0.08 \\
  Down projection
   & 6 & 1427.11
   & 1$\to$13 & 2666.80
   & 1 & 0.73 & 0.14 & 3$\to$12 & 0.07 \\
  Add \& Norm
   & 5$\to$13 & 551.04
   & 11 & 640.64
   & 0$\to$7 & 8.66 & 0.01 & 1$\to$12 & 0.27 \\
  Amortized Prefilling
   & / & 6.51
   & / & 8.95
   & / & 53.09 & 0.38
   & --- & --- \\
  Bootstrappings
   & / & 14021.84
   & / & 18439.68
   & / & 360.20 & 1.78 & / & \textbf{2.26} \\
  \hline
  \textbf{Total (GPU)}
   & / & 23332.15*
   & / & 32087.85*
   & / & 477.81* & 3.02 & / & \textbf{3.76} \\
  \hline
  \end{tabular}
  \caption{Per-decoder-layer latency breakdown for one generation step of
  LLaMA-3.1-8B (seconds).}
  \label{tab:breakdown}
{\par\footnotesize\raggedright
*Prior-work values are from Cachemir Table~5 at
$(n_0,n')=(64,512)$; starred totals are CPU times. Levels follow Cachemir (0\,=\,deepest); $a\to b$ denotes bootstrap-input and restored levels. Ours is CUDA-stream-synchronized GPU compute averaged over 32 consecutive layers on one A100-80GB PCIe at the same 512-token context under the released 1762-bit profile (exact total $3.7647$\,s/layer; Down projection triggers the $3\to 12$ refresh only in the two depth-7 layers).\par}
\end{table*}

\section{Evaluation}
\label{sec:evaluation}

\paragraph{Setup.}
Table~\ref{tab:breakdown} reports the per-layer comparison on an A100-80GB at a 512-token context; Tables~\ref{tab:mrpc} and~\ref{tab:wikitext_table} report complete 32-layer encrypted forwards on NVIDIA A100 GPUs, and Table~\ref{tab:runtime} measures the same decoder-stack boundary on one NVIDIA RTX~5090 (32\,GB). Each FHE run is compared with the same checkpoint in PyTorch. Unless the LoRA-adapted MRPC checkpoint is noted, we use non-fine-tuned LLaMA-3.1-8B. We evaluate a 64-bit control, compact 32- and 16-bit tiers, and the blockwise $\mathrm{Q8\_0}$ tier, which we refer to as 8-bit. All runs use CKKS with ring dimension $N=2^{16}$, $2^{15}$ slots, and scale $2^{40}$. The task and fidelity runs use a modulus chain with $\log_2(QP)=1774$ and the timing runs one with $\log_2(QP)=1762$, both within the 1777-bit dense-ternary bound of the 2018 Homomorphic Encryption Standard table as extended to $N=2^{16}$~\cite{hestd2018,phantomfhe} (see Appendix~\ref{sec:supp-security} for parameter-class scope and newer estimator caveats).
In the LoRA-adapted MRPC runs, the final RMSNorm and the two-logit classification head are also evaluated under FHE and the client decrypts two scalars, whereas in the non-fine-tuned MRPC and WikiText-2 runs the client decrypts the final hidden state and applies the final RMSNorm and output projection in plaintext.

\subsection{MRPC Accuracy and F1}
We evaluate two settings with contexts up to 512 tokens: the non-fine-tuned checkpoint on all 408 validation pairs and the LoRA-adapted checkpoint on 100 randomly sampled MRPC~\cite{mrpc} pairs. Every tier matches the PyTorch decisions in both settings, so quantization is visible only in the margin RMS. Relative to the non-fine-tuned 64-bit floor of $0.0177$, 32-bit adds $0$, 16-bit $0.0006$, and 8-bit $0.0084$, with no decision flip. The merged LoRA checkpoint reaches $89.00\%$ accuracy and $92.81\%$ F1, and its margin RMS stays within $0.0093$ of the $0.0341$ floor, with 8-bit the only tier more than $0.001$ away. Encrypted inference thus preserves both base-model reproduction and the utility of a task-adapted checkpoint.

\begin{table}[t]
    \centering
    \footnotesize
    \setlength{\tabcolsep}{3pt}
    \begin{tabular}{@{}lrrrrrr@{}}
        \toprule
        & \multicolumn{3}{c}{\textbf{Non-fine-tuned}}
        & \multicolumn{3}{c}{\textbf{LoRA-adapted (MRPC)}} \\
        \cmidrule(lr){2-4}\cmidrule(l){5-7}
        \textbf{System} & \textbf{Acc.} & \textbf{F1} & \textbf{RMS}
            & \textbf{Acc.} & \textbf{F1} & \textbf{RMS} \\
        \midrule
        PyTorch   & 68.38 & 81.22 & ---    & 89.00 & 92.81 & ---    \\
        64-bit    & 68.38 & 81.22 & 0.0177 & 89.00 & 92.81 & 0.0341 \\
        32-bit    & 68.38 & 81.22 & 0.0177 & 89.00 & 92.81 & 0.0340 \\
        16-bit    & 68.38 & 81.22 & 0.0183 & 89.00 & 92.81 & 0.0341 \\
        8-bit & 68.38 & 81.22 & 0.0261 & 89.00 & 92.81 & 0.0434 \\
        \bottomrule
    \end{tabular}
    \caption{MRPC accuracy (\%), F1 (\%), and decision-margin RMS
(FHE vs.\ PyTorch) across plaintext precision tiers for non-fine-tuned
and LoRA-adapted checkpoints.}
    \label{tab:mrpc}
\end{table}

\begin{table}[t]
    \centering
    \footnotesize
    \begin{tabular}{@{}lrrrr@{}}
        \toprule
        \multirow{2}{*}{\textbf{System}}
            & \multirow{2}{*}{\textbf{Top-1}}
            & \multicolumn{3}{c}{\textbf{Perplexity}} \\
        \cmidrule(l){3-5}
            & & \textbf{Token} & \textbf{Byte} & \textbf{Word} \\
        \midrule
        PyTorch & ---    & 10.371 & 1.696 & 12.368 \\
        64-bit  & 99/100 & 11.864 & 1.748 & 14.292 \\
        32-bit  & 99/100 & 11.525 & 1.736 & 13.853 \\
        16-bit  & 99/100 & 11.778 & 1.745 & 14.181 \\
        8-bit   & 98/100 & 12.292 & 1.762 & 14.847 \\
        \bottomrule
    \end{tabular}
    \caption{Next-token fidelity over 100 512-token WikiText-2 windows.
Top-1 counts windows whose FHE-derived argmax matches PyTorch; perplexity is
reported at token, byte, and word levels.}
    \label{tab:wikitext_table}
\end{table}

\subsection{WikiText Perplexity}

We evaluate one next-token target on 100 randomly sampled 512-token WikiText-2~\cite{merity2017pointer} windows, carrying ciphertexts through all 32 decoder layers; the probe windows used to compile the operator parameters (\S\ref{sec:overview}) are sampled independently of these evaluation windows. We report top-1 agreement and token-, byte-, and word-normalized perplexity in Table~\ref{tab:wikitext_table}. Encrypted inference matches PyTorch on 98--99 windows. The 64-bit control is 1.9 word-perplexity points above PyTorch; the 32-, 16-, and 8-bit gaps are 1.5, 1.8, and 2.5 points, and byte perplexity changes by at most 0.07, so the ordering among the first three tiers reflects run-to-run variation rather than a benefit of narrower storage.
A per-target analysis traces the gap to a single target, which accounts for all of the net excess negative log-likelihood of the 64-bit control over PyTorch (100.6\%, as the remaining 99 targets sit slightly below PyTorch in aggregate) and 99.4\% of that of the 8-bit tier.

\subsection{Running Time}
\label{sec:runtime}

Table~\ref{tab:runtime} reports a full 32-layer encrypted forward across
\emph{FHE-core}, \emph{cumulative loading}, and \emph{wall} times, alongside
the first uncached single-layer fetch (\emph{cold I/O}). FHE-core time stays
within $65.4$--$72.6$\,s across tiers (with relative standard deviation at
most $2.3\%$) because every format reconstructs the same full-scale RNS
plaintexts before the linear kernels. Narrower storage instead cuts
weight-loading cost: moving from 64-bit to 8-bit reduces cold single-layer
loading by $4.90\times$, cumulative loading by $25.6\times$, and wall time by
$64.2\%$. Loading stall (wall minus FHE-core) drops from $114.9$\,s to $7.3$,
$3.2$, and $1.8$\,s, and wall-time RSD falls from $24.2\%$ to $1.2\%$, because
the 86-GB 64-bit store exceeds the host's 62.67\,GiB RAM page cache. Narrower
tiers thus reduce loading stalls, not homomorphic computation.

\begin{table}[!ht]
  \centering
  \footnotesize\setlength{\tabcolsep}{2pt}
      \begin{tabular}{@{}lrrrr@{}}
  \toprule
        \multirow{2}{*}{\textbf{Tier}}
          & \multicolumn{3}{c}{\textbf{32-layer measured boundary (s)}}
          & \textbf{Cold I/O} \\
        \cmidrule(lr){2-4}\cmidrule(l){5-5}
          & FHE-core
          & Cum. load
          & Wall
          & (s, layer 0) \\
        \midrule
        64-bit
          & $72.56{\pm}0.72$
          & $363.43{\pm}90.75$
          & $187.45{\pm}45.41$
          & $5.997{\pm}0.122$ \\
        32-bit
          & $71.28{\pm}0.95$
          & $45.80{\pm}17.29$
          & $78.59{\pm}3.34$
          & $3.113{\pm}0.020$ \\
        16-bit
          & $69.10{\pm}1.57$
          & $18.04{\pm}4.72$
          & $72.32{\pm}1.99$
          & $1.692{\pm}0.025$ \\
        8-bit
          & $65.39{\pm}0.67$
          & $14.19{\pm}1.70$
          & $67.15{\pm}0.80$
          & $1.224{\pm}0.021$ \\
        \bottomrule
      \end{tabular}
  \caption{RTX~5090 timings under two measurement boundaries: means over ten 512-token, 32-layer forwards and pooled 10- and 20-repeat layer-0 cold-I/O runs. Cumulative loading sums per-thread I/O and can exceed wall time.}
  \label{tab:runtime}
\end{table}

\subsection{Memory Consumption}

The footprint comprises serialized weights, fixed engine and evaluation keys, and working ciphertexts. The 64-, \mbox{32-}, 16-, and 8-bit stores measure 85.899, 42.950, 21.475, and 12.080\,GB, or $8.1\times$--$57.5\times$ below Cachemir's reported 694\,GB. The engine and keys occupy 16.1\,GiB and a 512-token working set adds 4.3\,GiB (16.0\,MiB per fresh ciphertext).
Weights are expanded one BSGS diagonal at a time, so the device peak, including the transient expansion and transfer buffers, does not depend on the storage tier. It is 30.76\,GiB with the 8-bit store and 30.8\,GiB with the 64-bit store, within the 31.84\,GiB device memory of the RTX~5090. The tiers differ instead in host residency and I/O. Peak host memory is 5.2\,GiB with the 8-bit store against 10.48\,GiB with the 64-bit store, whose 86\,GB store no longer fits the host page cache.

\paragraph{Larger checkpoints.}
A LLaMA-3.1-70B layer holds 3.9$\times$ the linear parameters of 8B. Its layer~0 8-bit stores occupy 1.510\,GB, versus 56.9\,GB expanded at active 1762-bit chains (${\approx}85$\,GB scaling Cachemir's layout). On an A100-80GB at 512 tokens, encrypted layer~0 runs in 4.82\,s (5.12\,s at 64-bit) in 29.6\,GiB GPU memory with 7 logical bootstraps (8 with residual carry, matching 8B since 64 heads $\times$ 512 tokens fit $2^{15}$ slots) and $5.8\times 10^{-3}$ mean relative RMS to PyTorch (cosine $\ge 0.99997$, five held-out windows). Residency scales with width rather than depth, while contexts past 512 tokens split attention ciphertexts linearly.

\subsection{Scheme Comparison}

\begin{figure}[!t]
  \centering
  \includegraphics[width=0.62\linewidth]{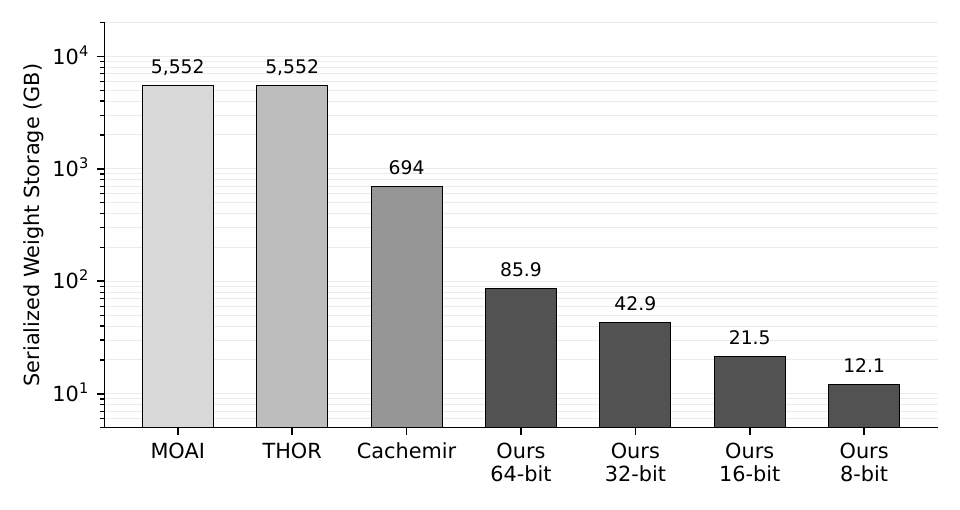}
  \caption{Serialized weight storage for LLaMA-3.1-8B (GB, log scale). Baseline bars show expanded-plaintext footprints reported by Cachemir (Figure~10 of~\cite{cachemir}), and \sysname bars show measured pre-RNS stores (Eq.~\eqref{eq:preencode}).}
  \label{fig:weight-memory}
\end{figure}

At a 512-token context on A100-80GB GPUs, \sysname takes $3.765$\,s/layer (Table~\ref{tab:breakdown}) versus Cachemir's reported $3.02$\,s/layer, establishing Cachemir-scale latency rather than a speedup. The four public-weight projections total $0.20$\,s/layer ($5.3\%$), while 257 logical bootstraps across 32 layers contribute $2.259$\,s/layer ($60.0\%$); both GPU systems remain orders of magnitude ahead of CPU-based MOAI and THOR. Of the $0.745$-s gap to Cachemir, $0.479$\,s lies in the bootstrapping row, so bootstrap throughput, not the number of softmax bootstrap boundaries, sets the difference. EncryptedLLM~\cite{decastro2025encryptedllm} also accelerates GPU inference, but for GPT-2 rather than an 8B model. Table~\ref{tab:nonlinear} and Figure~\ref{fig:weight-memory} show that \sysname trades bounded bootstrap overhead for an $8.1\times$--$57.5\times$ smaller weight store.

To isolate the two components (Table~\ref{tab:supp-isolation}), exact RNS expansion makes the 64-bit tier numerically identical to expanded plaintexts with compiled domains (Tables~\ref{tab:mrpc}--\ref{tab:wikitext_table}), so narrower tiers change only storage precision. Holding the fitter and Eq.~\eqref{eq:silu-admission} fixed, a network-wide SiLU domain requires mean degree 110 at depth 7 in every layer, whereas per-layer domains average degree 36.69 and depth 6.06, lowering depth in 30 of 32 layers (softmax gains also reflect approximation and scheduling changes).

\section{Limitations}
\label{sec:limitations}
\sysname optimizes deployment footprint rather than latency: with streamed projections down to 5.3\% of the step and bootstrapping at 60.0\%, further speedups require a faster bootstrap primitive. Our SiLU trades isolated precision for depth under the $2^{-14}$ end-to-end MLP admission gate, which MRPC and WikiText-2 validate. Finally, our end-to-end evaluation covers single next-token 32-layer forwards up to 512 tokens on English text; multi-token error accumulation, stronger distribution shifts, longer contexts, and full 80-layer LLaMA-3.1-70B runs remain untested.

\section{Conclusion}
\label{sec:conclusion}

We presented \sysname, a checkpoint-compilation system for public-model FHE inference. Streaming narrow pre-RNS weight plaintexts and compiling per-layer/head nonlinear domains fit the full LLaMA-3.1-8B decoder stack on a single consumer GPU with $8.1\times$--$57.5\times$ smaller weight storage, while matching every MRPC decision (base and LoRA) and 98--99/100 WikiText-2 next tokens. Future work includes 4-bit storage, cross-GPU latency studies, and end-to-end evaluation at larger scales and longer contexts.

\section*{Acknowledgments}
This work was supported by the Korea Institute of Police Technology (KIPoT) grant (RS-2026-25535833) and the Institute of Information \& Communications Technology Planning \& Evaluation (IITP) grant (RS-2026-25616928), funded by the Korean government (MSIT and KNPA).

\bibliography{aaai2027}

\clearpage
\onecolumn
\begin{center}
{\LARGE\bfseries Supplementary Material\par}
\end{center}
\vspace{0.5em}

\appendix
\setcounter{section}{0}
\setcounter{table}{0}
\setcounter{figure}{0}
\setcounter{algorithm}{0}
\setcounter{equation}{0}
\renewcommand{\thesection}{S\arabic{section}}
\renewcommand{\thesubsection}{S\arabic{section}.\arabic{subsection}}
\renewcommand{\thetable}{S\arabic{table}}
\renewcommand{\thefigure}{S\arabic{figure}}
\renewcommand{\thealgorithm}{S\arabic{algorithm}}
\renewcommand{\theequation}{S\arabic{equation}}

\section{Detailed Nonlinear Circuits}
\label{sec:supp-circuits}

This section gives the operation order omitted from the main paper.  The
softmax, SiLU, and RMSNorm parameters are derived once from public plaintext
traces and fixed before deployment; no client input or runtime statistic
changes the encrypted circuit.  We use $\odot$ for slotwise multiplication
and \textsc{ReduceSum} for the fixed rotation-and-add reduction over live
slots.

\subsection{Coupled-factor softmax}
\label{sec:supp-softmax}

For each checkpoint, decoder layer $\ell$, and attention head $h$, we fix
the parameter set
\[
\Pi^{\rm sm}_{\ell,h}
 =\bigl(c_{\ell,h},k_{\ell,h},P^{\rm exp}_{\ell,h},
   \{\delta_{r,\ell,h}\}_{r=0}^{k-1},\rho_{\ell,h},(5,5,3)\bigr).
\]
The public center and contraction place the score in the fitted exponential
domain. Recovery squaring reconstructs the original scale up to a public
headwise factor.  Because that factor multiplies every token equally, it
cancels when the numerator and denominator are normalized together.

Let $z_i$ denote the recovered exponential for token $i$.  For each packed
value block $b$, the runtime forms
\begin{equation}
D=\sum_i z_i,\qquad
N_b=\sum_i z_iV_{i,b},\qquad
O_b=N_b/D.
\label{eq:supp-softmax-fused}
\end{equation}
Instead of evaluating $D^{-1}$ separately and multiplying every $N_b$ by the
result, CKKStream applies each Goldschmidt correction to $D$ and all $N_b$
at once.  Only the shared correction product is bootstrapped at the two
non-final chunk boundaries, so the bootstrap count is independent of the
number of value blocks.

\begin{table}[H]
\centering
\footnotesize
\caption{Softmax parameters fixed for each checkpoint, layer, and attention
head.}
\label{tab:supp-softmax-policy}
\begin{tabularx}{\textwidth}{@{}p{0.12\textwidth}p{0.19\textwidth}X@{}}
\toprule
Parameter & Scope & Role \\
\midrule
$c_{\ell,h}$ & layer / head & Centers attention scores and fixes the exponential domain \\
$k_{\ell,h}$ & layer / head & Contracts the polynomial input by $2^k$ and sets the number of recovery squarings \\
$P^{\rm exp}_{\ell,h}$ & layer / head & Fixed exponential polynomial and evaluation plan \\
$\delta_{r,\ell,h}$ & layer / head / stage & Controls the public magnitude after each recovery squaring \\
$\rho_{\ell,h}$ & layer / head & Places the reduced denominator in the Goldschmidt convergence interval \\
$\mathcal C=(5,5,3)$ & global schedule & Partitions 13 corrections around exactly two bootstrap boundaries \\
\bottomrule
\end{tabularx}
\end{table}

\begin{algorithm}[H]
\footnotesize
\caption{Checkpoint-compiled homomorphic softmax}
\label{alg:supp-softmax}
\begin{algorithmic}[1]
\Require Encrypted scores $x$; encrypted value blocks $\{V_b\}_{b=1}^{B}$;
         public live-token mask $m$
\Require Public parameters $c_{\ell,h}$, $k$, $P_{\exp}$,
         $\{\delta_r\}_{r=0}^{k-1}$, reciprocal scale $\rho$,
         chunks $\mathcal C=(5,5,3)$
\Ensure Encrypted attention blocks $\{O_b\}_{b=1}^{B}$
\State $z\gets P_{\exp}((x-c_{\ell,h})/2^k)$
\For{$r=0,\ldots,k-1$}
  \State $z\gets \delta_r(z\odot z)$
\EndFor
\State $z\gets m\odot z$
\State $D\gets\textsc{ReduceSum}(z)$
\For{$b=1,\ldots,B$}
  \State $N_b\gets\textsc{ReduceSum}(z\odot V_b)$
\EndFor
\State $a\gets\rho D$
\For{$b=1,\ldots,B$}
  \State $O_b\gets\rho N_b$
\EndFor
\For{$q=1,\ldots,|\mathcal C|$}
  \State $a_w\gets a$; $P\gets1$
  \For{$j=1,\ldots,\mathcal C_q$}
    \State $g\gets2-a_w$
    \State $P\gets P\odot g$; $a_w\gets a_w\odot g$
  \EndFor
  \If{$q<|\mathcal C|$}
    \State $P\gets\textsc{Bootstrap}(P)$
  \EndIf
  \State $a\gets a\odot P$
  \For{$b=1,\ldots,B$}
    \State $O_b\gets O_b\odot P$
  \EndFor
\EndFor
\State \Return $\{O_b\}_{b=1}^{B}$
\end{algorithmic}
\end{algorithm}

In exact arithmetic, one Goldschmidt correction maps $a\mapsto a(2-a)$, so the
residual $e=1-a$ squares at every step and $|e_G|=|e_0|^{2^G}$ after $G$
corrections. Each correction multiplies the denominator and every numerator block by the same factor $P$, so $O_b$ converges to $N_b/D$ as the corrections accumulate. The reciprocal scale $\rho$ places the denominator range inside the
convergence interval and keeps the two bootstrapped correction products inside
their approximation domains; like every other compiled parameter, it is fixed
before deployment and never depends on encrypted inputs.

\subsection{Layer-aware SiLU circuit}
\label{sec:supp-silu}

For MLP layer $\ell$, let $\{g_{\ell}^{(t)}\}_t$ be the gate traces
obtained from the fixed public probe set.  We set
\begin{equation}
D_\ell=1.2\max_t\lVert g_{\ell}^{(t)}\rVert_\infty,
\qquad
\widetilde W^{\rm gate}_\ell=D_\ell^{-1}W^{\rm gate}_\ell.
\label{eq:supp-silu-fold}
\end{equation}
The encrypted gate projection therefore produces
$z_\ell=g_\ell/D_\ell\in[-1,1]$ without an extra homomorphic
normalization.  We fit
$P_\ell(z)\approx\operatorname{SiLU}(D_\ell z)$ and fix the polynomial
basis, coefficients, degree, and evaluation plan.  We consider monomial
Paterson--Stockmeyer and Chebyshev BSGS candidates that fit within depth 7.

\begin{algorithm}[H]
\footnotesize
\caption{Layer-aware encrypted gated MLP}
\label{alg:supp-silu}
\begin{algorithmic}[1]
\Require Encrypted layer input $x$; public
         $\widetilde W^{\rm gate}_\ell$, $W^{\rm up}_\ell$,
         $W^{\rm down}_\ell$
\Require Compiled polynomial $P_\ell$ and its fixed evaluation plan
\Ensure Encrypted MLP output $y$
\State $z\gets\widetilde W^{\rm gate}_\ell x$
       \Comment{$z=g_\ell/D_\ell$}
\State $u\gets W^{\rm up}_\ell x$
\State $s\gets\textsc{EvalPoly}(P_\ell,z)$
       \Comment{$s\approx\operatorname{SiLU}(g_\ell)$}
\State $h\gets s\odot u$
\State $y\gets W^{\rm down}_\ell h$
\State \Return $y$
\end{algorithmic}
\end{algorithm}

We select the polynomial using the whole gated-MLP path rather than the SiLU
stage alone.  For each candidate, we measure errors after the SiLU polynomial,
after the SwiGLU product, and after $W_{\rm down}$, and require
\begin{equation}
\max\{\epsilon_{\rm SiLU},\epsilon_{\rm SwiGLU},
      \epsilon_{\rm down}\}\le 2^{-14}.
\label{eq:supp-silu-admission}
\end{equation}
The resulting construction supports degrees up to 112, uses no bootstrap,
and has multiplicative depth 7.  The reported worst discrepancy over the three
boundaries is $5.92\times10^{-5}$.

\subsection{Wide-domain RMSNorm circuit}
\label{sec:supp-rmsnorm}

For hidden dimension $d$, RMSNorm computes
\begin{equation}
v=\epsilon+\frac{1}{d}\sum_{j=1}^{d}x_j^2,
\qquad
y_i=\gamma_i x_i v^{-1/2}.
\label{eq:supp-rmsnorm-target}
\end{equation}
For each checkpoint, layer $\ell$, and normalization site $s$, we fix a
public upper bound $U_{\ell,s}$, a normalized lower endpoint $\underline{u}_{\ell,s}$,
an affine initializer $(a_{\ell,s},b_{\ell,s})$, an iteration count
$T_{\ell,s}$, and the public live-slot mask $m$.  The encrypted circuit
evaluates
$u=v/U_{\ell,s}\in[\underline{u}_{\ell,s},1]$ and initializes
$z_0=a_{\ell,s}+b_{\ell,s}u$.

\begin{algorithm}[H]
\footnotesize
\caption{Checkpoint-compiled encrypted RMSNorm}
\label{alg:supp-rmsnorm}
\begin{algorithmic}[1]
\Require Encrypted packed activation $x$; public $\gamma$, $\epsilon$,
         hidden dimension $d$, and live-slot mask $m$
\Require Public parameters $U$, affine initializer $(a,b)$, and
         iteration count $T$
\Ensure Encrypted normalized activation $y$
\State $r\gets m\odot(x\odot x)$
\State $v\gets\epsilon+d^{-1}\textsc{ReduceSum}(r)$
\State $u\gets U^{-1}v$
\State $z\gets a+b u$
\For{$t=0,\ldots,T-1$}
  \State $g\gets\tfrac12(3-u\odot z\odot z)$
  \State $g\gets1+m\odot(g-1)$
         \Comment{identity on inactive slots}
  \State $z\gets z\odot g$
\EndFor
\State $y\gets U^{-1/2}(\gamma\odot x\odot z)$
\State \Return $y$
\end{algorithmic}
\end{algorithm}

The identity background is necessary because packed reductions leave inactive
slots in the ciphertext.  On a live slot, $m=1$ and the Newton--Schulz
correction is applied; on an inactive slot, $m=0$, hence $g=1$ and the value
is unchanged.  If $e_t=1-u z_t^2$, exact arithmetic gives
\begin{equation}
e_{t+1}=\frac{e_t^2(3+e_t)}{4},
\label{eq:supp-rmsnorm-error}
\end{equation}
so a valid affine initializer enters a quadratically contracting regime.  The
resulting circuit reaches 15.65 bits of precision at multiplicative depth 14.

\section{Cryptographic Configuration and Security}
\label{sec:supp-crypto}

\subsection{CKKS parameters}
\label{sec:supp-params}

The task and fidelity experiments use the first profile. The RTX~5090
full-forward measurements, the A100 per-layer comparison (Table~4), and the
A100 70B layer-0 evaluation use the released 1762-bit timing profile
described in \S S4. The security check
of \S S2.3 is computed from the exact chains listed here.

\begin{table}[H]
\centering
\caption{CKKS parameter profiles. Both chains satisfy the 1777-bit
key-modulus bound of the HE-Standard classical 128-bit class at $N=2^{16}$.}
\label{tab:ckks-parameter-profiles}
\begin{tabular}{lcccr}
\toprule
Profile & Ring / slots / scale & Data chain & Key switching & $\log_2(QP)$ \\
\midrule
Task and fidelity & $2^{16}/2^{15}/2^{40}$ & 16 public + 17 engine levels & four 58-bit specials & 1774 \\
Timing (released) & $2^{16}/2^{15}/2^{40}$ & 14 public + 15 engine levels & five 60-bit specials & 1762 \\
\bottomrule
\end{tabular}
\end{table}

In the task and fidelity configuration, bootstrapping restores the
ciphertext to chain index~$16$, leaving 15 rescale transitions before the next
refresh. Hybrid key switching uses four 58-bit special primes (232 bits in
total); these primes are used for key switching and do not reduce the
data-level depth.

\subsection{Evaluation keys and memory}
\label{sec:supp-keys}

The public evaluation material consists of the CKKS context, relinearization
keys, Galois keys, and bootstrapping keys. Rotation keys are deduplicated by
rotation amount, retained at the highest modulus level at which they are used,
and shared by BSGS linear layers and the approximate-DFT stages of
bootstrapping.  For the RTX~5090 measurements, the engine and evaluation
keys occupy 16.1\,GiB and the 512-token working set adds approximately
4.3\,GiB, as reported in the main paper.

\subsection{Security evaluation}
\label{sec:supp-security}
Security is evaluated from the exact coefficient-modulus chain rather than
from the number of levels alone. For a dense ternary secret at ring dimension
$N = 2^{16}$, the classical 128-bit parameter class of the 2018 Homomorphic
Encryption Standard (published up to $N=2^{15}$ at 881 bits and extended to
$N=2^{16}$ under the same methodology in SEAL/Phantom) admits a combined key
modulus of up to 1777 bits. Bootstrapping uses sparse-secret key encapsulation
around a dense ternary main secret. Both profiles of
Table~\ref{tab:ckks-parameter-profiles} satisfy this 1777-bit bound:
\[
\log_2(QP) =
\begin{cases}
1774, & \text{task and fidelity},\\
1762, & \text{timing (released)},
\end{cases}
\]
each below 1777 bits. The two profiles differ in the number of levels and in
the special-prime budget, so each chain is checked against the bound
independently rather than inferred from the first. Because concrete lattice
attack-cost estimates continue to evolve under newer estimators beyond the
2018 standard table, we report this check explicitly as compliance with the
2018 HE-Standard 128-bit classical parameter class.

\section{Evaluation Details}
\label{sec:supp-evidence}

This section clarifies the decryption and post-processing steps that are not
shown in the numerical tables of the main paper.

\begin{table}[H]
\centering
\small
\caption{Decryption and readout boundaries across evaluation cohorts.}
\label{tab:supp-boundaries}
\begin{tabularx}{\textwidth}{@{}p{0.18\textwidth}p{0.34\textwidth}X@{}}
\toprule
Experiment & Encrypted output & Post-decryption work \\
\midrule
MRPC, base (408) & The client decrypts the final hidden state after the layer-31 residual & Host float64 final RMSNorm, two-row Yes/No readout, decision, accuracy, F1, and margin aggregation \\
MRPC, LoRA (100) & The final RMSNorm and public two-row Yes/No head are evaluated homomorphically; the client decrypts two scalar ciphertexts & Decision, accuracy, F1, and margin aggregation \\
WikiText fidelity & The client decrypts the final hidden state after the layer-31 residual & Host float64 final RMSNorm, chunked vocabulary projection, top-$k$, and perplexity \\
Runtime & The final hidden state is decrypted within the reported wall-time measurement & Host final RMSNorm and fixed diagnostic head are inside wall time; full-vocabulary projection and serialization are outside \\
\bottomrule
\end{tabularx}
\end{table}

For the base checkpoint, the public probe inputs and the WikiText-2 evaluation
windows were sampled independently from the same public split. The fidelity
results measure how faithfully the encrypted pipeline reproduces PyTorch on
these windows.

\begin{table}[H]
\centering
\small
\caption{Storage scheme versus domain rule. The streamed row changes only the
SiLU domain rule, with the same fitter and the criterion of
Eq.~\eqref{eq:supp-silu-admission}; the softmax gains in the main paper also
include approximation and scheduling changes.}
\label{tab:supp-isolation}
\begin{tabularx}{\textwidth}{@{}p{0.16\textwidth}XX@{}}
\toprule
Weights & Network-wide domain & Per-layer domain \\
\midrule
Expanded & Cachemir, as reported & Numerically equal to the 64-bit tier (exact RNS expansion) \\
Streamed & SiLU mean degree 110, depth 7 in all 32 layers & SiLU mean degree 36.69, mean depth 6.06; lower depth in 30 of 32 layers \\
\bottomrule
\end{tabularx}
\end{table}

For layer~0 of LLaMA-3.1-70B, the four streamed projection stores (query, output, fused gate/up, and down; 20{,}480 plaintexts) occupy 1.510\,GB in the 8-bit tier versus 10.737\,GB at 64-bit, against 56.91\,GB when expanded at active 1762-bit chains ($W_q$: 9.66\,GB, $W_o$: 4.29\,GB, gate/up: 21.47\,GB, down: 21.47\,GB; 150.32\,GB across all 14 limbs). Evaluated end to end on an A100-80GB PCIe over five held-out 512-token WikiText-2 windows using frozen training-set policies (monomial degree-14 depth-6 SiLU and conditioned $G{=}16$ coupled-factor softmax), encrypted layer~0 runs in $4.819 \pm 0.001$\,s with 8-bit weights ($1.933$\,s across 7 logical bootstraps; 8 with a $0.309$-s carried-residual refresh for layers $1$--$79$) versus $5.120 \pm 0.001$\,s at 64-bit, at 29.63\,GiB peak GPU memory (22.46\,GiB engine/keys) and 15.04\,GiB peak host RSS (24.63\,GiB at 64-bit). Mean output relative RMS against float64 PyTorch is $5.77 \times 10^{-3}$ (minimum cosine $0.999977$) for 8-bit versus $5.98 \times 10^{-3}$ ($0.999969$) for 64-bit, and OS-cold single-layer disk loading drops $6.43\times$ ($80.76 \pm 0.45$\,s to $12.55 \pm 0.17$\,s over three repeats).

\subsection{Bootstrap Schedule versus Primitive Throughput}
\label{sec:supp-bootstrap-attribution}

This section expands the per-layer latency comparison of the main paper, where
CKKStream takes $3.765$\,s/layer against Cachemir's reported $3.02$\,s/layer.
We distinguish three quantities that are otherwise easy to conflate:
\emph{bootstrap depth}, the number of sequential refresh boundaries on a
dependency path; \emph{bootstrap volume}, the number of ciphertexts refreshed
across packed blocks; and \emph{bootstrap time}, the aggregate latency realized
by a particular backend. The first is a circuit property, whereas the latter
two additionally depend on packing, batching, cryptographic parameters, and the
implementation of the bootstrap primitive.

For the nonlinear operators compared in the main paper, CKKStream does not
incur a larger sequential bootstrap schedule than the closest prior GPU
system.  Its coupled-factor softmax uses two sequential bootstrap boundaries,
versus four for THOR/Cachemir.  Only the shared Goldschmidt correction product
is refreshed at these boundaries, so this count is independent of the number
of value blocks.  The layer-aware SiLU requires no bootstrap, while RMSNorm
has multiplicative depth 14 rather than 16 or 20.  Thus, the higher measured
latency is not evidence that checkpoint compilation introduces a deeper
nonlinear circuit.

The current A100 implementation is nevertheless limited by realized bootstrap
throughput.  Its 257 logical ciphertext refreshes across 32 layers take
2.259~s per layer, or 60.0\% of the 3.765-s total, whereas Cachemir reports
1.78~s of bootstrapping within a 3.02-s layer.  Of the resulting 0.745-s total
difference, 0.479~s, or approximately 64\%, lies in the bootstrapping row; all
remaining rows together differ by 0.265~s.  This decomposition locates the
dominant remaining gap in aggregate bootstrap execution rather than in additional
sequential refresh boundaries introduced by CKKStream.

Because the two systems use different backends and cryptographic
configurations, these end-to-end rows are not a matched, count-normalized
bootstrap microbenchmark.  We therefore do not attribute the full difference
to a particular kernel or report a per-bootstrap speed ratio.  Bootstrap
kernel optimization and batching are orthogonal to quantized plaintext
streaming and checkpoint-compiled domains, and would reduce the dominant
remaining cost without changing either design.

\section{Artifact and Configuration Provenance}
The code archive records the released configuration of each experimental
lineage, with binding hashes for the compiled policies and campaign
manifests. For the A100 per-layer lineage, the released configuration
consolidates the key-switching budget from six to five 60-bit special
primes ($\log_2(QP)=1762$), leaving the data-level chain ($Q = 1462$ bits)
and the compiled nonlinear circuits unchanged. Table~4 reports the re-collected
five-prime A100 measurement, which executes 257 logical refreshes across
32 layers (averaging $2.259$\,s/layer for bootstrapping and $1.505$\,s/layer
for non-bootstrap operations, for $3.765$\,s/layer total, down from 287
logical refreshes and $3.884$\,s/layer prior to consolidation).

\end{document}